\documentclass[pdflatex,sn-nature]{sn-jnl}
\usepackage{graphicx}%
\usepackage{multirow}%
\usepackage{amsmath,amssymb,amsfonts}%
\usepackage{amsthm}%
\usepackage{mathrsfs}%
\usepackage[title]{appendix}%
\usepackage{xcolor}%
\usepackage{textcomp}%
\usepackage{manyfoot}%
\usepackage{booktabs}%
\usepackage{algorithm}%
\usepackage{algorithmicx}%
\usepackage{algpseudocode}%
\usepackage{listings}%
\usepackage{tabularx}
\usepackage{placeins}

\newcommand{\github}[1]{\url{https://github.com/MInDS-lab-UTFPR/US_cultural_Scenes_dataset}}
\newcommand{\website}[1]{\url{https://minds-lab-utfpr.github.io/US_cultural_Scenes_dataset/}}
\newcommand{\zenodoLink}[1]{\url{https://doi.org/10.5281/zenodo.23645534}}

\begin{document}

\title[Spatiotemporal cultural scenes indicators]{Spatiotemporal cultural scenes indicators for the United States from Google Places data}

\author*[1]{\fnm{Gustavo H.} \sur{Santos}}\email{gustavohenriquesantos@alunos.utfpr.edu.br}

\author[2]{\fnm{Daniel} \sur{Silver}}

\author[3]{\fnm{Terry N.} \sur{Clark}}

\author[1,2]{\fnm{Thiago H.} \sur{Silva}}

\affil[1]{\orgname{Universidade Tecnol\'ogica Federal do Paran\'a}, \orgaddress{\city{Curitiba}, \country{Brazil}}}

\affil[2]{\orgname{University of Toronto}, \orgaddress{\city{Toronto}, \country{Canada}}}

\affil[3]{\orgname{University of Chicago}, \orgaddress{\city{Chicago}, \country{USA}}}

\abstract{
Point-of-interest (POI) data from location-based platforms are widely used to study cities but typically describe amenities rather than their cultural meanings. \textit{Scenes Theory} provides a sociologically grounded framework for representing places through fifteen cultural dimensions, yet large-scale longitudinal implementations remain limited. We release annual Scenes profiles for all 50 U.S. states and the District of Columbia from 2015 to 2021. Previously established Yelp-based Scenes scores are transferred to 4.9 million Google Places venues through semantic mapping, and 658.6 million reviews are used to estimate venue activity periods. Venue-level Scenes vectors are aggregated into H3 cells at resolutions 6, 7, and 8, ZIP Code Tabulation Areas, and Census tracts. Each geography-year record includes fifteen Scenes dimensions plus venue and category counts. The release also provides the Google Places category-to-Scenes mapping, processing code, and a synthetic sample. Technical validation assesses geographic coverage, temporal stability, spatial-resolution sensitivity, and sensitivity to the choice of embedding model.
}

\keywords{Scenes Theory, cultural scenes, point-of-interest data, Google Places, spatiotemporal data, H3}

\maketitle

\section*{Background \& Summary}
\label{sec:background}

Cities and communities are complex systems that are embedded in complex systems \cite{Batty2012,urbansci6040088}. Within any city, there are typically deeply sedimented residential, economic, political, and cultural patterns that are often regularly reproduced through the daily conduct of life, from the commute to the downtown business district to dropping off children at the local school to the calendar of festivals and events \cite{Schelling1971,Moro2021,urbansci6040086}. At the same time, these reliable historical patterns are exposed to innovations, variations, and unpredictable disturbances, which make them dynamic and evolving \cite{urbansci6040089,10.1371/journal.pone.0245357}. For example, new communication technologies may change the relationship between home and work, just as they may alter the perceived value of in-person interaction in local venues. Even more, all of these internal dynamics take place within inter-city networks that, at a higher level, recapitulate this interplay of stability and change, while also directly impacting what occurs within cities through, for example, migration \cite{niceWeather} and the diffusion of innovations \cite{urbansci6040087}.

Urban social science has long emphasised material and demographic factors, such as jobs, industries, race and ethnicity. Complementary traditions treat \textit{culture} as both a cause and an outcome of where people live and work \cite{silver2016scenescapes}. Census and administrative data, often available only at coarse scales such as census tracts \cite{massey1988dimensions,acs_migration}, rarely capture fine-grained cultural information, forcing researchers to rely on crude proxies such as education. Location-based social networks (LBSNs) such as Google Places \cite{gubert2025jisa} and Foursquare \cite{foursquare1,foursquare2} now make it possible to observe both urban micro-dynamics and detailed patterns of local cultural life.

\textit{Scenes Theory} \cite{silver2016scenescapes} understands culture as a system of symbols and meanings expressed through local activities and organizations. It characterizes places through fifteen dimensions (for example glamour, transgression, locality and tradition), grouped into three domains: theatricality, authenticity and legitimacy. Scores were originally hand-coded for POI categories, so they can be aggregated across spatial units to compare places. Unlike inductive approaches that cluster check-ins and POIs \cite{foursquare1,SILVA201795}, whose results can be hard to relate to sociological concepts \cite{Cranshaw2021,foursquare1}, Scenes provides theory-based, interpretable measures. They have been used to study technology clusters and regional economic outcomes \cite{sakamoto2021hexagons}, residential preferences (younger residents and more transgressive neighbourhoods, retirees and more locally authentic ones) \cite{silver2016scenescapes}, mobility between culturally similar neighbourhoods \cite{silva2025relational}, population--culture relationships \cite{silvasilver2025epb}, cross-country cultural similarity \cite{gubert2025jisa}, agreement with survey-based patterns \cite{gubert2025asonam}, and the recommendation of urban areas \cite{webmedia25Gustavo,santos2025cityhood}.

Scenes measures have, however, not been available at national scale over time. We therefore release the U.S. Cultural Scenes dataset: annual (2015--2021) Scenes profiles built from 4.9 million Google Places venues, for ZIP Code Tabulation Areas (ZCTAs), Census tracts and H3 cells at resolutions 6, 7 and 8. ZCTAs and tracts link readily to demographic, socioeconomic and health data \cite{census_zcta,census_tracts}; H3, a hierarchical hexagonal grid developed by Uber \cite{uber_h3_repo}, supports comparison across scales independently of administrative boundaries. The source data contain venue metadata and Google category labels but no cultural measures. The release adds fifteen Scenes scores for each unit and year, with venue and category counts, using category scores originally coded for Yelp (a U.S.-based platform on which users find and review local businesses). It consolidates precursor versions used in earlier studies \cite{gubert2025jisa,gubert2025asonam,silva2025relational} into a national longitudinal dataset, with documentation and technical validation to support independent reuse.

\section*{Methods}
\label{sec:methods}

\begin{figure}[hbt!]
\centering
\includegraphics[width=0.7\linewidth]{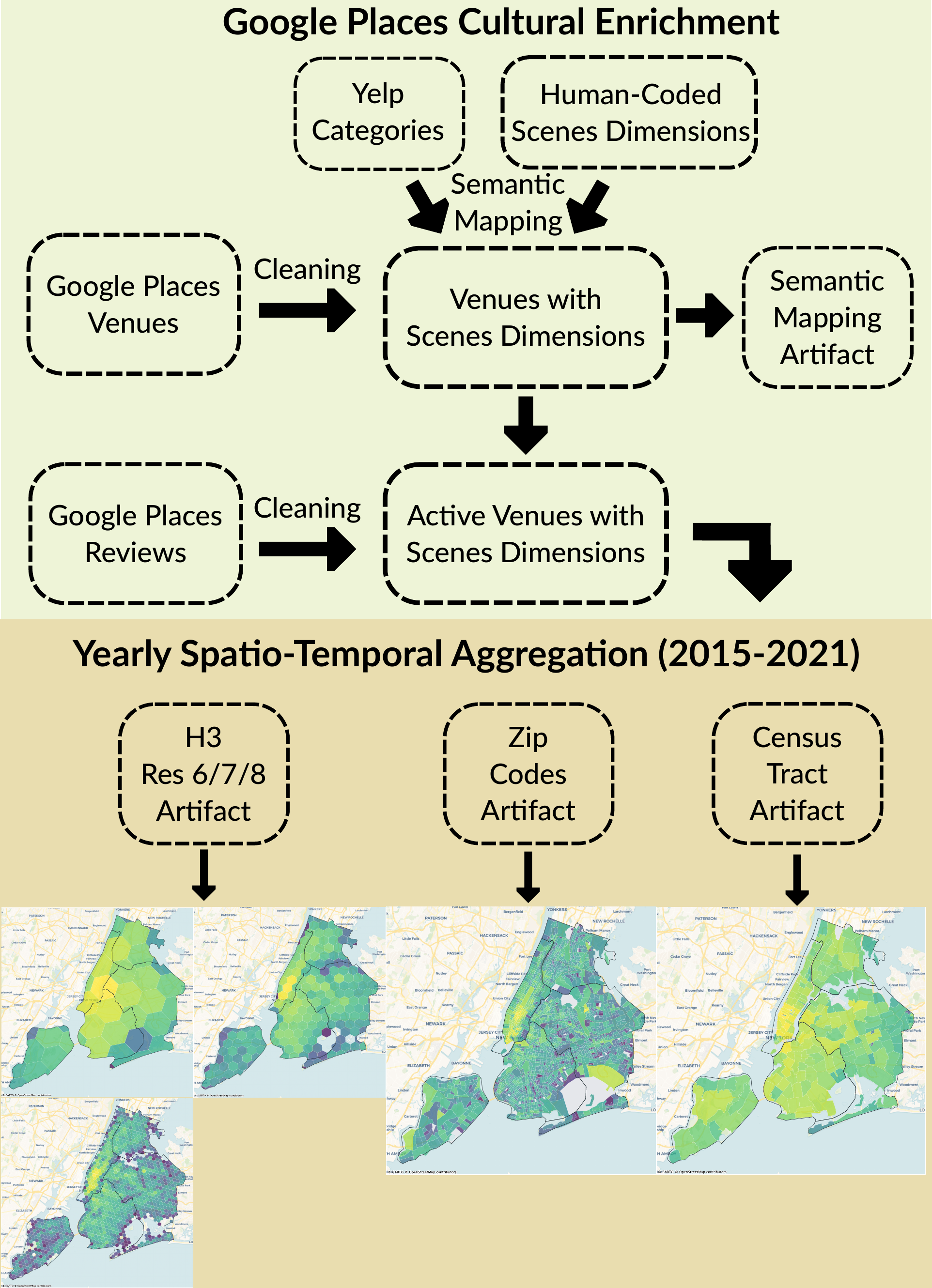}
\caption{Dataset construction pipeline. (1) Cleaning, semantic mapping of Scenes scores to venues, and estimation of venue active years from reviews. (2) Yearly aggregation into H3 cells, ZCTAs and Census tracts, 2015--2021 (New York City shown).}

\label{fig:methodology_architecture}
\end{figure}

In this section, we describe the methodology used to construct the U.S. Cultural Scenes dataset. As illustrated in Fig. \ref{fig:methodology_architecture}, the pipeline consists of two main stages. First, we clean the Google Places data, transfer previously established Yelp-based Scenes scores to Google Places venues through semantic mapping, and use a review-based temporal proxy to estimate the years in which each venue was active. Second, we aggregate the venues enriched with Scenes scores by year into H3 cells at resolutions 6, 7, and 8, ZIP Code Tabulation Areas (ZCTAs), and Census tracts for the 2015--2021 period.

\subsection*{Google Places data}

We use the Google Local Reviews (2021) dataset released by the UCSD McAuley Lab\footnote{\url{https://mcauleylab.ucsd.edu/public_datasets/gdrive/googlelocal/}} \cite{li2022uctopic,yan2023personalized}, which contains Google Maps business metadata and reviews from the United States through September 2021. A review is a star rating (1--5) that a user gives to a single venue, often with a short text comment; we use only the review dates. The data therefore describe venues that people have chosen to review. The McAuley Lab (University of California San Diego) collected these venue records and reviews from Google Maps and released them for research, mainly on recommender systems. The original release contains 4,963,111 venues and 666,324,103 reviews. Of these venues, 4,941,894 have a usable Scenes vector and review-based temporal information, and 4,926,489 are retained within the geographic coverage of the released dataset. The review database contains approximately 658.6 million reviews, which are used to estimate venue activity periods based on the first and last observed review years. The data are concentrated in the 2015--2021 period, which defines the temporal coverage of this release. Details of the preprocessing from the source records to the processed review database are provided in the accompanying code repository.

\subsection*{Spatial assignment}

Venue coordinates were assigned to H3 resolution-8 cells, from which resolution-7 and resolution-6 identifiers were derived using the H3 logical hierarchy \cite{uber_h3_repo}. ZIP Code Tabulation Area (ZCTA) and Census tract identifiers were assigned by spatially joining venue coordinates to the 2025 U.S. Census Bureau TIGER/Line geographic boundaries. The same geographic boundary vintage was used for all years in the 2015--2021 period, providing a consistent spatial reference for the longitudinal profiles. All released spatial products are restricted to the 50 states and D.C.

\subsection*{Scenes Theory}

\textit{Scenes Theory} conceptualizes the cultural character of places as a multidimensional configuration of symbolic meanings expressed through the venues found in neighborhoods \cite{silver2016scenescapes}. The framework characterizes venues along fifteen theoretically grounded dimensions, organized in three groups, each comprising five dimensions: \textit{theatricality}, which concerns styles of public performance and self-presentation; \textit{authenticity}, which concerns the bases through which places and identities are experienced as genuine or fake; and \textit{legitimacy}, which concerns the principles through which practices and ways of life are regarded as right or wrong. Table \ref{tab:scene_dimensions} describes the 15 dimensions.

\begin{table*}[thb]
\centering
\caption{\textbf{The fifteen cultural dimensions used in the U.S. Cultural Scenes dataset.} The dimensions are organized into three meta-domains from Scenes Theory. The descriptions summarize the cultural meanings captured by each dimension and provide an intuitive interpretation of relatively lower and higher scores.}
\label{tab:scene_dimensions}
\tiny
\renewcommand{\arraystretch}{1.12}
\begin{tabular}{
    >{\raggedright\arraybackslash}p{1.6cm}
    >{\raggedright\arraybackslash}p{5.8cm}
    >{\raggedright\arraybackslash}p{1.6cm}
    >{\raggedright\arraybackslash}p{1.6cm}
}
\toprule
\textbf{Dimension} & \textbf{What the dimension represents} & \textbf{Lower scores} & \textbf{Higher scores} \\
\midrule

\multicolumn{4}{l}{\textbf{Theatricality}} \\
Glamour & Emphasis on style, allure, sophistication, fashion, and attractive outward presentation. & More ordinary & More glamorous \\
Neighborliness & Emphasis on interpersonal warmth, familiarity, sociability, and community-oriented interaction. & More socially distant & More neighborly \\
Transgression & Emphasis on challenging or departing from conventional styles, behaviors, and social expectations. & More conventional & More transgressive \\
Formality & Emphasis on convention, ceremony, rules, and regulated modes of appearance and conduct. & More informal & More formal \\
Exhibitionism & Emphasis on visibility, display, performance, and attracting the attention of others. & More reserved & More exhibitionistic \\
\midrule
\multicolumn{4}{l}{\textbf{Authenticity}} \\
Locality & Emphasis on cultural meanings grounded in a particular place and in locally rooted identity. & More global/non-local & More locally rooted \\
Ethnicity & Emphasis on cultural meanings grounded in ethnic heritage, customs, traditions, or collective identity. & Less ethnically marked & More ethnically marked \\
State & Emphasis on cultural meanings grounded in state or national institutions, identities, symbols, or traditions. & Less state-oriented & More state-oriented \\
Corporateness & Emphasis on formal organizations, established brands, and standardized organizational identities. & More independent & More corporate \\
Rationality & Emphasis on reason, knowledge, planning, and deliberate choice. & Less rationalized & More rationalized \\
\midrule
\multicolumn{4}{l}{\textbf{Legitimacy}} \\
Tradition & Emphasis on inherited customs, historical continuity, and established ways of doing things. & More novel & More traditional \\
Self-Expression & Emphasis on individuality, originality, creativity, and acting in one's own way. & More prescribed & More self-expressive \\
Charisma & Emphasis on exceptional personalities, distinctive personal authority, or extraordinary qualities. & More routine & More charismatic \\
Egalitarian & Emphasis on equality, reciprocal respect, and universal treatment of persons. & Less egalitarian & More egalitarian \\
Utilitarian & Emphasis on practical usefulness, efficiency, productivity, and achievement of concrete ends. & Less utilitarian & More utilitarian \\
\bottomrule
\end{tabular}
\end{table*}

Each dimension is represented by a score from 1 to 5, with lower and higher scores indicating different degrees along that dimension, and 3 indicating a neutral value. For example, a location with a high score on glamour may emphasize style and sophistication, while a  location with a low glamour score may be more ordinary. The original category-level Scenes scores were produced using a structured coder protocol involving training materials, a coding handbook, and iterative independent coding \cite{silver2016scenescapes}. 

\subsection*{Semantic Mapping}

\begin{figure}[h]
\centering
\includegraphics[width=\linewidth]{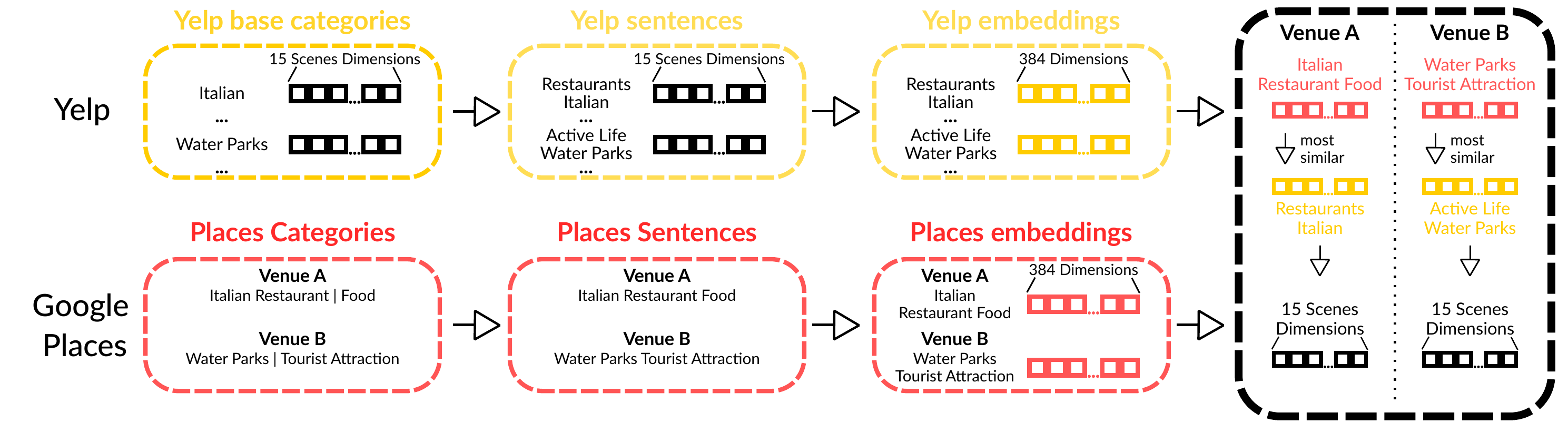}
\caption{Semantic mapping of Yelp category Scenes scores to Google Places venues \cite{gubert2025jisa}. Yelp categories (with their parent category) and Google Places category labels are written as short descriptions, embedded with Sentence-BERT (\texttt{all-MiniLM-L6-v2}) and matched by cosine similarity.}
\label{fig:mapping}
\end{figure}

We use previously established Yelp category-level Scenes scores applied in earlier studies \cite{silvasilver2025epb,gubert2025jisa,gubert2025asonam}. These scores were transferred to Google Places categories following the semantic mapping procedure introduced in \cite{gubert2025jisa}. The resulting Google Places category-to-Scenes mapping serves as the input to the dataset construction pipeline. We also reproduce the semantic mapping procedure using the original embedding model and five alternatives to assess its reproducibility and sensitivity to model choice. Figure \ref{fig:mapping} illustrates this process.

Yelp organizes its categories hierarchically. To provide additional semantic context, each Yelp category is represented by a descriptive ``sentence'' that concatenates its taxonomic levels. For example, the category ``Amusement Parks'' can be represented together with its higher-level category ``Active Life'' (Fig. \ref{fig:mapping}). For the reproduction and embedding-model sensitivity analyses conducted in this study, we use a reference table of 1,543 Yelp leaf categories and 4,569 Google Places categories. All 1,543 leaf categories are candidates for matching; 1,276 of them are the closest match of at least one Google Places category.

Google Places venues may be associated with multiple category labels. Following \cite{gubert2025jisa}, generic labels such as \textit{establishment} and \textit{point of interest} are removed, and descriptive sentences are constructed from the remaining Google Places category information and the corresponding Yelp leaf categories. The Yelp and Google Places descriptions are embedded using Sentence-BERT \cite{reimers2019sentencebert} with the \texttt{all-MiniLM-L6-v2} model. The embedding model transforms the category's text into a numerical representation that can be compared. Cosine similarity is then used to identify the most semantically similar Yelp description, and its fifteen-dimensional Scenes vector is transferred to the corresponding Google Places category representation. When multiple category representations are associated with a venue, their Scenes vectors are averaged to obtain the venue-level Scenes vector, following Scenes Theory \cite{silver2016scenescapes} methodology. Further details on the construction of category descriptions and the semantic matching procedure are provided in \cite{gubert2025jisa}.

\subsection*{Yearly Spatio-Temporal Aggregation}
\label{sec:aggregation}

To construct longitudinal Scenes profiles, we estimate venue activity periods using the first and last observed review years. A venue is inferred to be active in year $t$ if $f_v \leq t \leq l_v$, where $f_v$ and $l_v$ denote its first and last observed review years, respectively. Venues without review-based temporal information are excluded.

Each venue $v$ is represented by a Scenes vector $\mathbf{s}_v \in \mathbb{R}^{15}$, obtained by averaging the Scenes vectors of its mapped categories. Let $V_{g,t}$ denote the set of venues inferred to be active within spatial unit $g$ in year $t$. The corresponding Scenes profile is computed as:

\begin{equation}
    \mathbf{S}_{g,t} =
    \frac{1}{|V_{g,t}|}
    \sum_{v \in V_{g,t}} \mathbf{s}_v.
    \label{eq:scenes_aggregation}
\end{equation}

Each venue contributes equally, regardless of its number of reviews or categories. Geography-year combinations without eligible venues are omitted. Venue locations and venue-level Scenes vectors are held constant across years; temporal variation therefore arises exclusively from changes in the set of venues inferred to be active.

\subsection*{Ethics Statement}
This study uses previously collected Google Places establishment and review data to produce geographic summaries; no individuals were recruited or contacted. Review records were used to estimate each venue's first and last review year. The released datasets contain geography-by-year Scenes scores and venue counts, but no review text, reviewer identifiers, establishment names, addresses, or exact coordinates. Source records are not redistributed. These measures describe observed amenities, not the characteristics of residents or reviewers. Because some geographic cells contain few venues, users should interpret fine-scale results with care.

\section*{Data Records}
\label{sec:data_records}

\subsection*{Provided datasets}
The release includes five geography-year datasets covering H3 cells at resolutions 6, 7, and 8, ZIP Code Tabulation Areas (ZCTAs), and Census tracts from 2015 to 2021. Throughout this paper, a \textit{spatial unit} is one area for which a Scenes profile is computed (an H3 cell, a ZCTA, or a Census tract). Each row represents a spatial unit in a year in which at least one venue is inferred to be active. The datasets are distributed in Apache Parquet format and can be accessed using standard data-analysis tools, such as \texttt{pandas} in Python and \texttt{arrow} in R. The files are:

\begin{itemize}
    \item \texttt{urban\_scenes\_h3\_r6.parquet} -- 608,799 rows, 107,684 distinct H3 resolution-6 cells;
    \item \texttt{urban\_scenes\_h3\_r7.parquet} -- 1,637,718 rows, 304,101 distinct H3 resolution-7 cells;
    \item \texttt{urban\_scenes\_h3\_r8.parquet} -- 3,754,121 rows, 696,365 distinct H3 resolution-8 cells;
    \item \texttt{urban\_scenes\_zcta.parquet} -- 213,871 rows, 32,083 distinct ZCTAs;
    \item \texttt{urban\_scenes\_tract.parquet} -- 585,498 rows, 84,132 distinct Census tracts.
\end{itemize}

Table \ref{tab:datadictionary} documents the variables common to these released files. Additionally, a sixth file, \texttt{category\_scene\_mapping.csv}, provides the Google Places category-to-Scenes mapping for 4,569 categories. Each row contains a Google Places category label and its scores across the fifteen Scenes dimensions, allowing researchers to assign Scenes scores to other POI datasets that use compatible Google Places category labels. It is important to note that 18.3\% of these categories have neutral vectors, with all fifteen Scenes scores equal to 3. 

\begin{table}[h]
\caption{Data dictionary for the five \texttt{urban\_scenes\_*} files (Scenes dimensions in alphabetical order).}\label{tab:datadictionary}
\begin{tabular}{@{}ll@{}}
\toprule
Variable & Meaning \\
\midrule
\texttt{geo\_id} & Spatial-unit identifier: H3 cell string, ZCTA code, or 11-digit Census tract FIPS \\
\texttt{year} & Reference year (2015--2021) \\
\texttt{Charisma} \dots \texttt{Utilitarian} & Mean of each of the 15 Scenes Theory dimensions across active venues \\
\texttt{n\_venues} & Number of active venues in the spatial unit in that year \\
\texttt{n\_categories} & Number of distinct Google Places categories among those venues \\
\botrule
\end{tabular}
\end{table}

\section*{Technical Validation}
\label{sec:technical_validation}

In this section, we evaluate the technical quality of the dataset through four complementary checks: (1) geographic coverage, (2) temporal coverage, (3) sensitivity to spatial resolution, and (4) sensitivity to the choice of embedding model.

\subsection*{Geographic coverage}

\begin{figure}[htb]
\centering
\includegraphics[width=\linewidth]{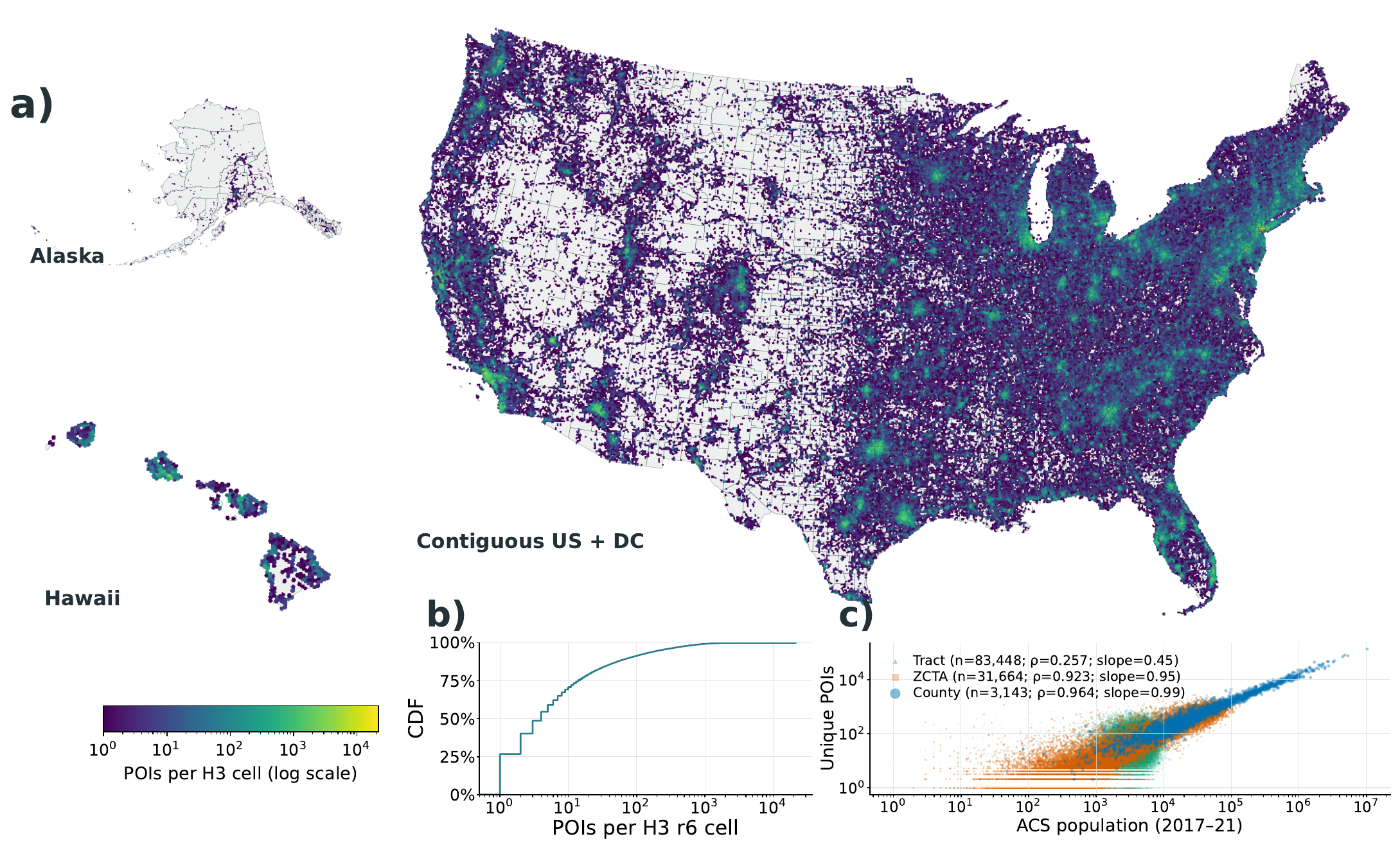}
\caption{Geographic coverage of Google Places venues. \textbf{a)} Distinct venues per H3 resolution-6 cell (about 36\,km$^2$), logarithmic colour scale shared across the contiguous U.S., Alaska and Hawaii; grey land has no venues; county outlines from the 2025 Census cartographic boundary files. \textbf{b)} Cumulative distribution of venues per occupied cell. \textbf{c)} Venue counts against ACS 2017--2021 population (log--log) for counties ($n=3{,}143$; Spearman's $\rho=0.964$; slope 0.99), ZCTAs ($n=31{,}664$; $\rho=0.923$; slope 0.95) and Census tracts ($n=83{,}448$; $\rho=0.257$; slope 0.45).}
\label{fig:01_geographic_coverage_real}
\end{figure}

Figure \ref{fig:01_geographic_coverage_real} shows the geographic coverage of Google Places venues in all years. It uses H3 resolution 6 cells (about 36 km$^2$), colored by the number of distinct Google Places venues they contain on a logarithmic scale. Among more than 100,000 non-empty H3 cells, about 27\% contain exactly one POI, and only 29\% contain more than 10 POIs. Coverage is highly uneven across space, with the largest venue counts concentrated in dense urban areas and substantially lower counts in sparsely populated regions. This spatial pattern is consistent with the relationship between venue coverage and population. Using American Community Survey data from 2017--2021 \cite{NHGIS}, venue counts are strongly correlated with population at the county and county-equivalent level ($n=3,143$; Spearman's $\rho=0.964$) and at the ZCTA level ($n=31,664$; $\rho=0.923$), but the association is substantially weaker at the Census tract level ($n=83,448$; $\rho=0.257$). Census tracts are designed to contain broadly similar population sizes and therefore vary considerably in geographic area and land use. Moreover, POIs reflect the concentration of commercial and civic activity rather than residential population alone, which helps explain the weaker tract-level association.

\subsection*{Temporal Coverage}

\begin{figure}[htb]
\centering
\includegraphics[width=\linewidth]{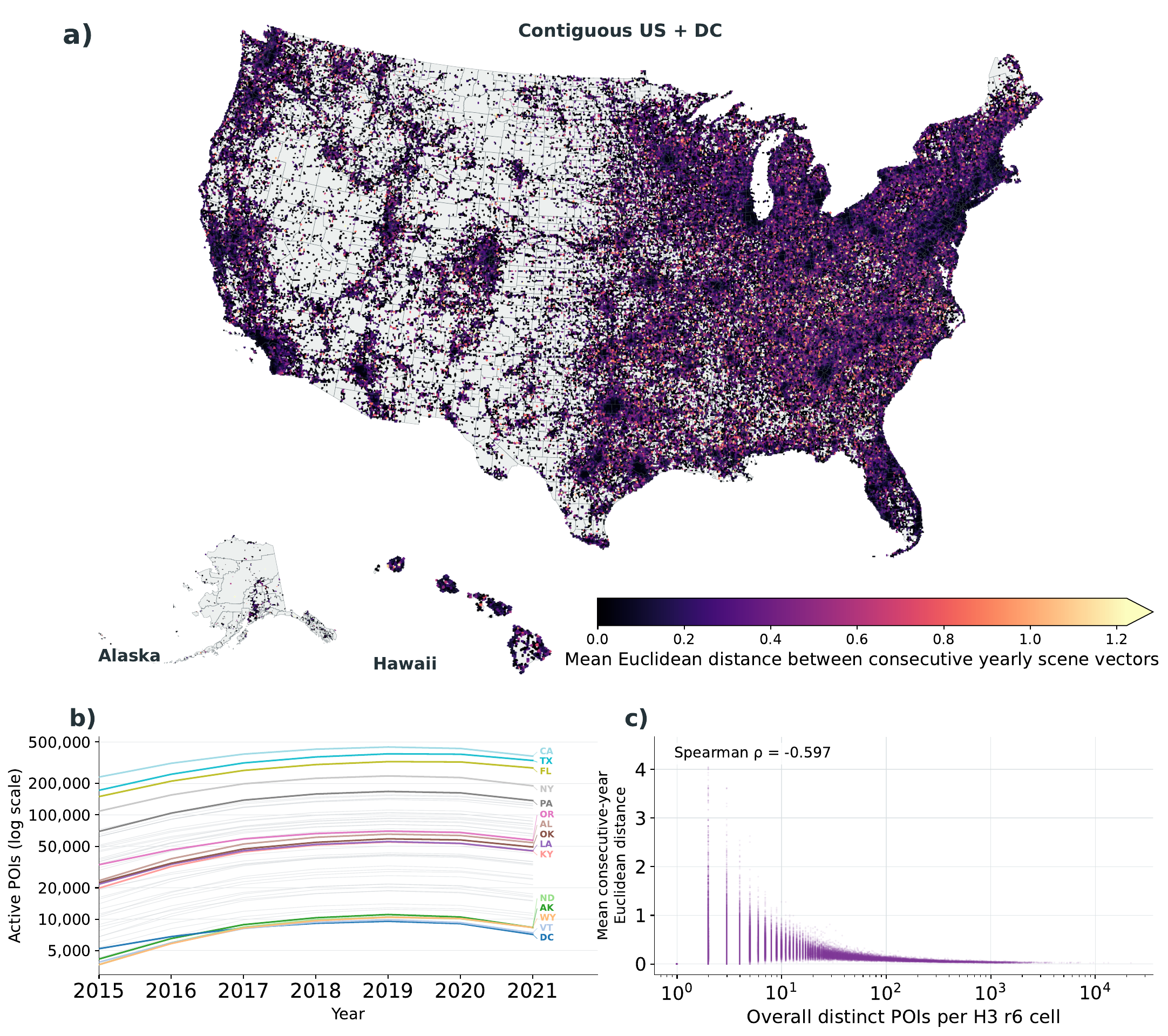}
\caption{Temporal stability of Scenes profiles at H3 resolution 6. \textbf{(a)} Mean Euclidean distance between a cell's Scenes vectors in consecutive years (2015--2016 to 2020--2021); 101,258 cells with at least one pair, 500,636 comparisons; cells without a pair are uncoloured. \textbf{(b)} Venues inferred to be active, by state and year. \textbf{(c)} Venues per cell against mean year-to-year change; Spearman correlation among cells with non-zero change.}
\label{fig:03_mean_scene_change_h3_r6_real}
\end{figure}

To examine year-to-year changes in the Scenes profiles, we computed the Euclidean distance between consecutive yearly Scenes vectors for H3 resolution 6 cells. As shown in Fig. \ref{fig:03_mean_scene_change_h3_r6_real}, panel (a), the mean of these distances varies spatially across the United States. Across approximately 100,000 H3 cells, the median cell-level mean Euclidean distance is 0.18, with 25\% of cells showing no change. Change is largest in the first years of the release, with median distances of 0.17 and 0.16 for 2015--2016 and 2016--2017, respectively. It is smaller during 2017--2020 (median 0.03--0.06), followed by an increase to 0.10 in 2020--2021.

Panel (b) provides context for these temporal patterns by showing variation in the number of venues inferred to be active in each state over time. Using the first and last observed review years as proxies for a venue's active period, the inferred number of active POIs is lowest in 2015, increases through 2019, and declines thereafter. The decline overlaps with the COVID-19 period, but should not be interpreted directly as venue closures. In particular, the source dataset extends only through September 2021, so the final year is only partially observed.

Panel (c) examines the relationship between venue coverage and temporal variation. To quantify whether cells with more POIs exhibit greater temporal stability, we computed the Spearman correlation between POI coverage and year-to-year variation in Scenes profiles. POI coverage is measured as the number of distinct POIs in each H3 cell, while temporal variation is measured as the mean Euclidean distance between that cell's Scenes vectors in consecutive years. Considering only cells with non-zero year-to-year change, the resulting correlation was $\rho=-0.597$. This negative association indicates that, among cells that changed, those with more POIs tend to exhibit lower year-to-year variation in their Scenes profiles.

\subsection*{Spatial-Resolution Sensitivity}

\begin{figure}[htb]
\centering
\includegraphics[width=\linewidth]{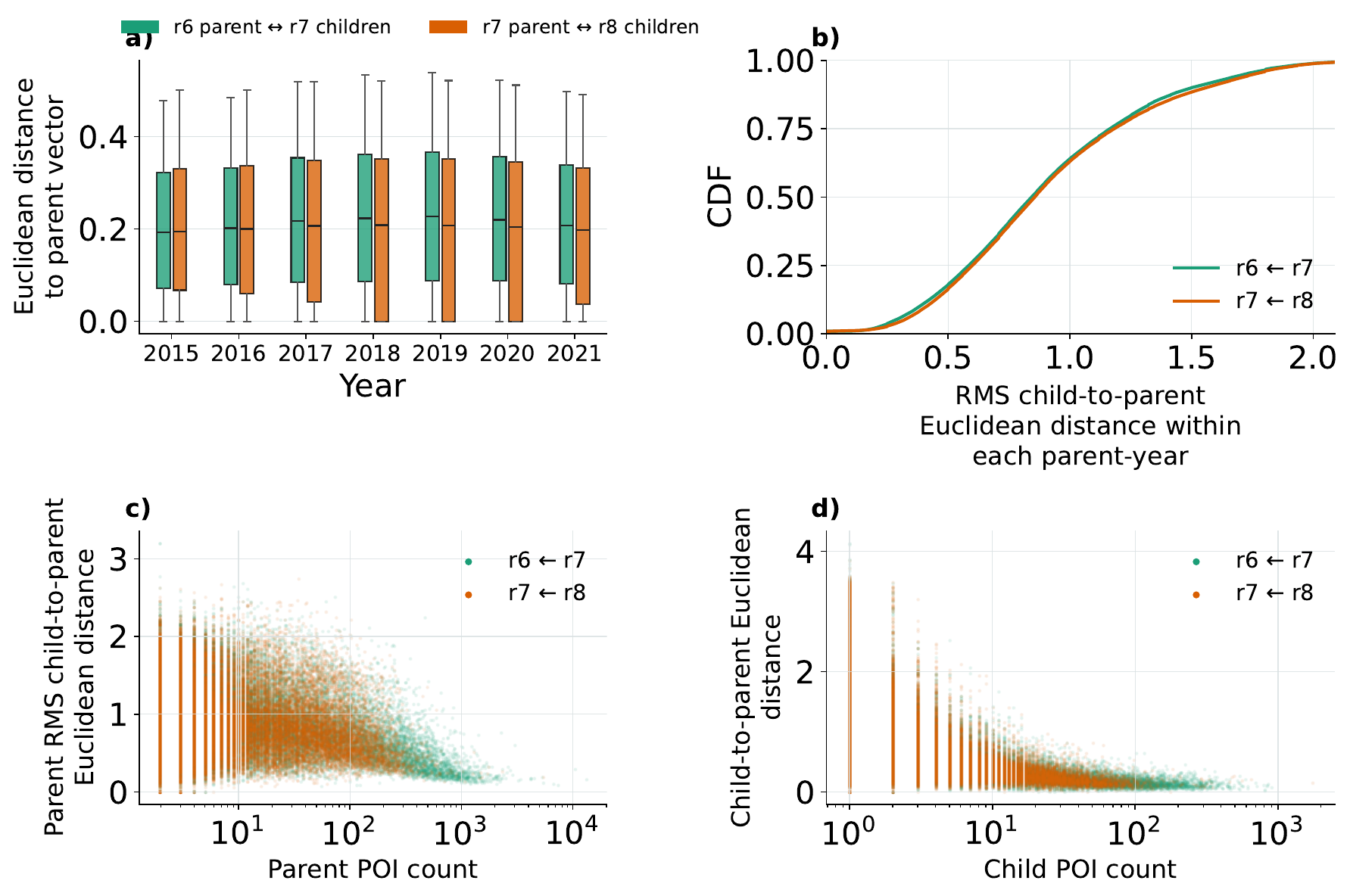}
\caption{Sensitivity of Scenes vectors to H3 resolution: parent cells versus their occupied children one resolution finer (green: r6$\leftarrow$r7; orange: r7$\leftarrow$r8), 2015--2021. \textbf{(a)} Distance between a parent's vector and the unweighted mean of its children's vectors, by year (parents with $\geq$2 children). \textbf{(b)} Cumulative distribution of the root mean square (RMS) child-to-parent distance per parent. \textbf{(c)} Parent RMS distance against parent venue count. \textbf{(d)} Child-to-parent distance against child venue count.}
\label{fig:04_h3_spatial_sensitivity_summary_real}
\end{figure}

We also analysed sensitivity to spatial resolution using the logical hierarchy of H3, in which finer-resolution cells are assigned to coarser parent cells. We compared resolution 6 parent cells with their resolution 7 children, and resolution 7 parent cells with their resolution 8 children. As shown in Fig. \ref{fig:04_h3_spatial_sensitivity_summary_real}, panel (a), the Euclidean distance between each parent Scenes vector and the unweighted mean of its occupied children's Scenes vectors varies little across years. This indicates that the sensitivity of the aggregated Scenes profiles to H3 resolution is relatively stable over time. Panel (b) summarizes variation among child cells within their parent cells using the root mean square (RMS) child-to-parent Euclidean distance. The similar cumulative distributions for the two resolution pairs indicate that the degree of within-parent heterogeneity is broadly comparable when moving from resolution 6 to 7 and from resolution 7 to 8.

\begin{figure}[htb]
\centering
\includegraphics[width=\linewidth]{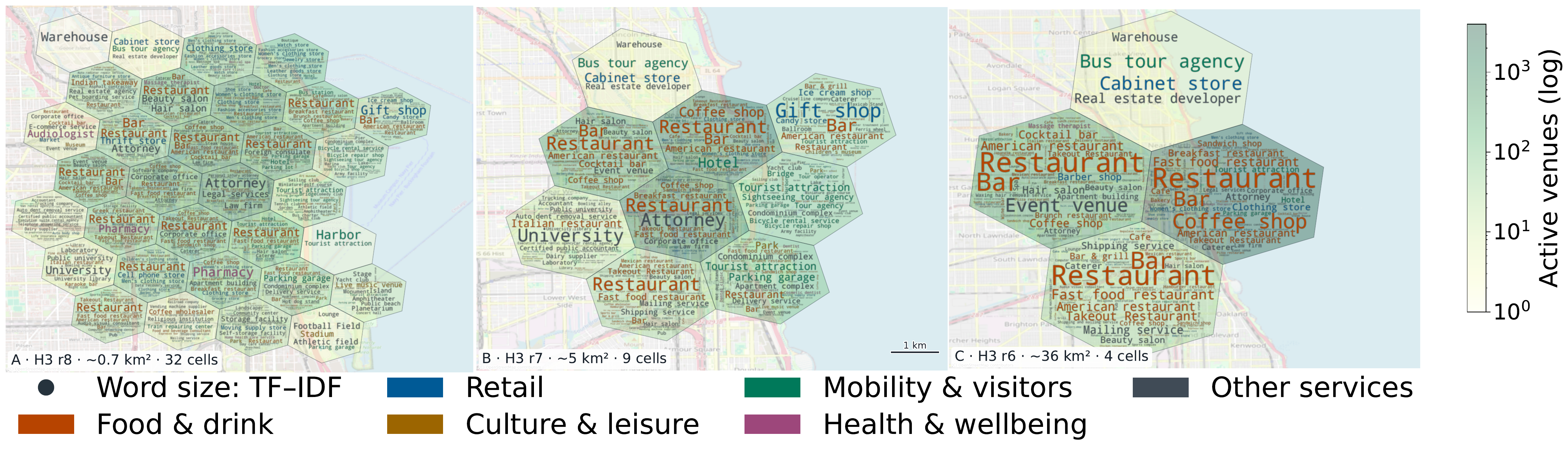}
\caption{Venue categories in the central Chicago Loop at H3 resolutions \textbf{(a)} r8 (about 0.7\,km$^2$; 32 cells), \textbf{(b)} r7 (about 5\,km$^2$; 9 cells) and \textbf{(c)} r6 (about 36\,km$^2$; 4 cells), using the same 4,390 venues active in 2021. Word clouds show each cell's categories sized by TF--IDF (each cell is a document), so sizes show distinctiveness within a panel and are not comparable across panels; hexagon shading shows active venues (log scale).}

\label{fig:07_loop_category_tfidf_resolutions}
\end{figure}

Panel (c) relates within-parent heterogeneity to the number of POIs in the parent cell. Substantial child-to-parent variation remains even among parent cells with large numbers of POIs, indicating that greater venue coverage does not necessarily imply spatial homogeneity. At the individual child-cell level, panel (d) shows a tendency for child-to-parent distances to decrease as the number of POIs in the child cell increases. These child-to-parent differences indicate that some variation among finer-resolution Scenes profiles is not represented by the corresponding coarser parent profile.

Because Scenes vectors are derived from the categories of venues within each cell, child-to-parent differences can also reflect local concentrations of venue types that are averaged when moving to coarser spatial units. Fig.~\ref{fig:07_loop_category_tfidf_resolutions} provides an illustrative example from the central Chicago Loop. In one r8 cell, \textit{Attorney} accounts for 71 of 819 venues (8.7\%) and has the highest TF--IDF score. The category becomes less distinctive in its r7 parent and falls outside the five highest-ranked categories in its r6 parent. This example illustrates how a category concentration that is prominent at a fine spatial resolution can become less prominent after aggregation into larger H3 cells.

\subsection*{Embedding-Model Sensitivity}

\begin{figure}[htb]
\centering
\includegraphics[width=\linewidth]{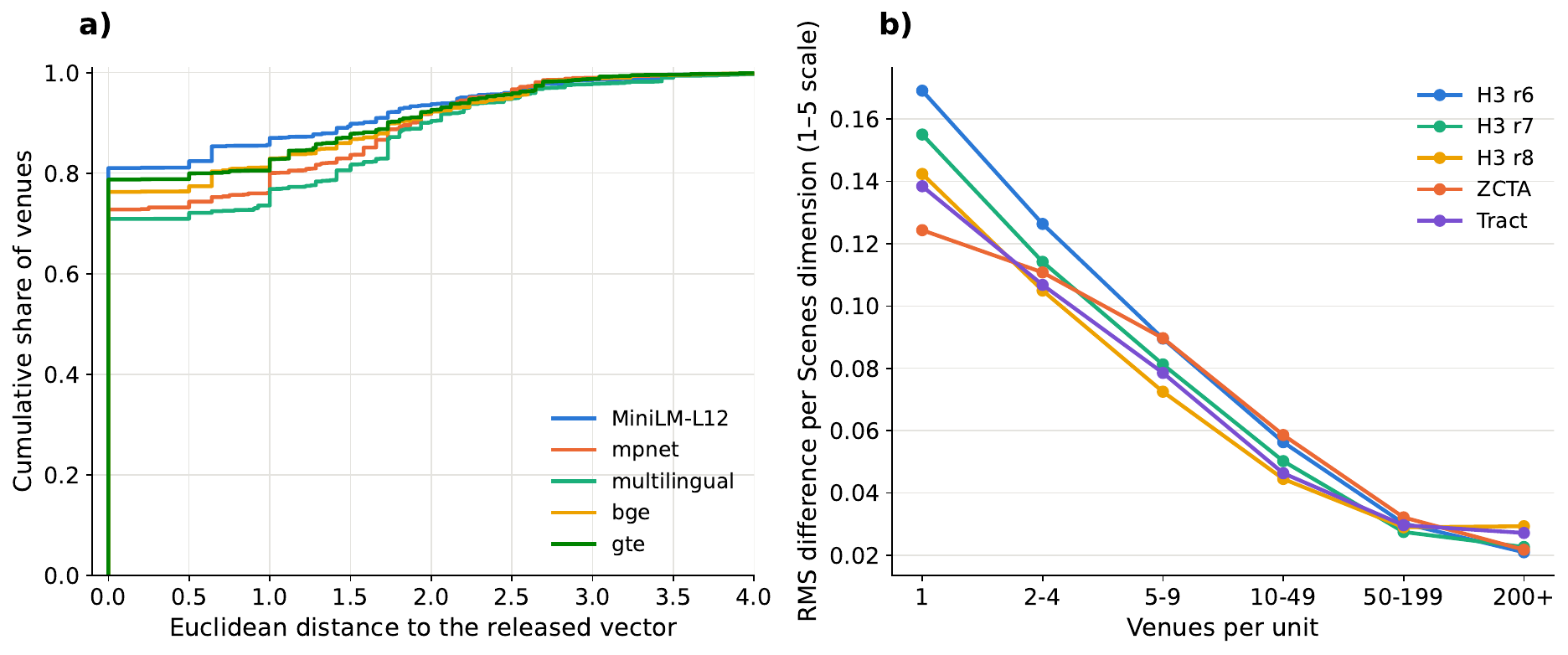}
\caption{Sensitivity of the Scenes profiles to the embedding model used for category matching. \textbf{(a)} Cumulative distribution of Euclidean distances between category Scenes vectors under each alternative model and the released mapping, weighted by the number of venues carrying each category. \textbf{(b)} Mean root mean square (RMS) difference per Scenes dimension between each spatial unit's profile under the alternative and released mappings, averaged over the five alternative models and grouped by the number of venues inferred to be active in 2019, for H3 resolutions 6--8, ZCTAs, and Census tracts. RMS differences are expressed in the same units as the individual Scenes dimensions, which range from 1 to 5.}
\label{fig:07_model_sensitivity_units}
\end{figure}

We also evaluated the sensitivity of the semantic mapping to the choice of embedding model. We repeated the Yelp-to-Google Places matching step using five alternative models (\texttt{all-MiniLM-L12-v2}, \texttt{all-mpnet-base-v2}, \texttt{paraphrase-multilingual-MiniLM-L12-v2}, \texttt{bge-base-en-v1.5}, and \texttt{gte-base}) and compared the resulting Scenes vectors with those in the released mapping. As shown in Fig. \ref{fig:07_model_sensitivity_units}, panel (a), between 71\% and 81\% of venue-category assignments retain the
same Scenes vector as in the released mapping, depending on
the embedding model. Among assignments whose vectors change,
the frequency-weighted mean Euclidean distance ranges from
1.7 to 1.8, corresponding to an RMS difference of approximately
0.44--0.46 points per dimension. The following analysis examines
how these category-level differences propagate to aggregated
spatial profiles.

To assess how embedding-model differences propagate from category matching to aggregated spatial profiles, we recomputed the Scenes profiles of all spatial units under each alternative model using approximately 4.3 million venues inferred to be active in 2019. For each spatial unit, we computed the Euclidean distance between its profile under the alternative model and under the released mapping. We also centred each profile by subtracting the corresponding national mean and computed the Pearson correlation across the fifteen dimensions between the resulting deviation profiles. This correlation measures whether the alternative and released mappings identify similar patterns of dimension-level deviation from the national mean. Figure \ref{fig:07_model_sensitivity_units}, panel (b), reports the mean root mean square (RMS) difference per Scenes dimension between the alternative and released profiles, averaged over the five alternative models. The RMS difference decreases with venue count, from approximately 0.14--0.17 points per dimension for single-venue H3 cells to 0.04--0.06 for units with 10--49 venues and approximately 0.03 for units in the highest venue-count bins. These differences are expressed on the same 1--5 scale as the individual Scenes dimensions. This pattern indicates that differences introduced by the choice of embedding model are increasingly attenuated as more venues contribute to the spatial profile.

When distances are weighted by venue count, the mean Euclidean distance ranges from 0.10 to 0.21 across the five spatial representations, corresponding to RMS differences of approximately 0.03--0.05 points per Scenes dimension. The corresponding deviation-profile correlations range from 0.84 to 0.88, indicating that the alternative mappings generally preserve which Scenes dimensions distinguish a spatial unit from the national profile. Unweighted mean distances are larger (0.17--0.44), reflecting the greater influence of units with sparse venue coverage when every spatial unit receives equal weight. Overall, sensitivity to the embedding model decreases as venue coverage increases, while profiles based on few venues require greater caution.

\FloatBarrier

\section*{Usage Notes}
\label{sec:usage_notes}

\begin{figure}
    \centering
    \includegraphics[width=1\linewidth]{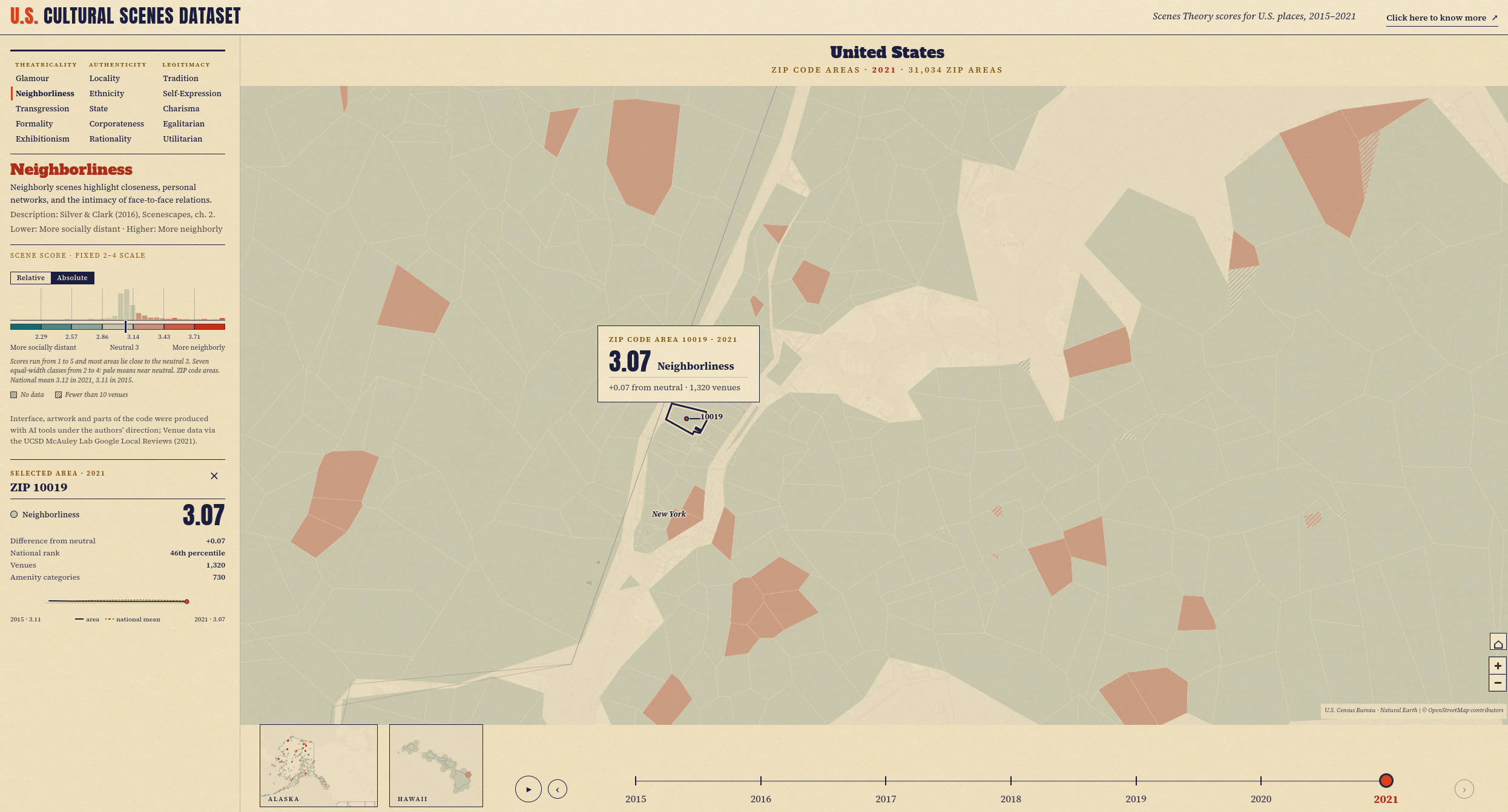}
    \caption{Companion Web app to the U.S. Cultural Scenes Dataset showing the Neighbourliness score of a ZIP Code Tabulation Area (ZCTA) in Manhattan, New York. The web app allows researchers to see a U.S.-scale overview of the different scenes, how the areas changed over time and how they compare to other regions.}
    \label{fig:web_app_view}
\end{figure}

\textbf{Linking and choosing a spatial unit.} ZCTA and Census tract records link through \texttt{geo\_id} to ACS, NHGIS and other Census-based products, provided that geographic definitions and vintages match those of this release (2025 boundaries for all years). H3 files give fixed grid cells independent of administrative boundaries: resolution 6 suits metropolitan-scale analyses, and resolutions 7 and 8 neighbourhood-scale detail. Because finer cells reveal variation that coarser cells average out, we recommend checking that key associations hold across resolutions, and reporting any that do not; large differences between a parent cell and its children can reflect real heterogeneity rather than measurement error.

\textbf{Filtering by venue count.} Profiles based on few venues are sensitive to individual venues and to the choice of embedding model, especially below about ten venues (Technical Validation). We recommend testing alternative minimum venue-count thresholds, considering weighting by venue count, and reporting whichever is used.

\textbf{Interpreting temporal change.} Venue activity is inferred from first and last review years, not verified opening and closing dates, so changes in a profile may reflect venue turnover, changes in reviewing activity or platform adoption. Venue categories are fixed over time, so changes in what individual venues offer are not captured. The source ends in September 2021, so the final year is only partially observed.

\textbf{Coverage and interpretation.} Coverage is concentrated in urban and commercial areas, and informal or private establishments may be under-represented. Scenes scores describe the observed amenity landscape, not the characteristics of residents, and should not be interpreted at the individual level.

\textbf{Reusing the category mapping.} \texttt{category\_scene\_mapping.csv} assigns Scenes vectors to other POI datasets that use compatible Google Places category labels, for other regions or periods. Users should check that labels match those in the mapping; categories absent from it need separate treatment.

\section*{Data Availability}

The datasets described in this study are archived on Zenodo \cite{us_cultural_scenes_dataset} (\zenodoLink{}) under a CC BY 4.0 license. The five spatial-unit datasets are provided in Parquet format, and the category-to-Scenes mapping is provided in CSV format.

The project GitHub repository (\github{}) provides documentation, usage examples, and a synthetic dataset for testing the processing workflow. The original Google Places records are not redistributed. An interactive companion website (\website{}) enables researchers to visualize the fifteen Scenes dimensions across U.S. ZCTAs, compare geographic areas, and explore temporal variation (Fig.~\ref{fig:web_app_view}).

\section*{Code Availability}
\label{sec:code_availability}

The Python code used for constructing the dataset, including processing, aggregation, and technical validation, is available in the project GitHub repository (\github{}) with an MIT license, together with environment specifications and installation instructions. The source code for the companion web application is available in the same repository.


\newpage
\section*{Author Contributions}

Daniel Silver, Terry Clark, and Thiago Silva conceived the dataset. Gustavo Santos developed the code for acquiring, storing, and processing the Google Local Reviews data from the UCSD McAuley Lab, performed the semantic mapping and embedding procedures, constructed the released datasets, and conducted the technical validation analyses. Thiago Silva and Daniel Silver validated the code and analyses. Gustavo Santos, Daniel Silver, Terry Clark, and Thiago Silva wrote the manuscript. All authors reviewed and approved the final manuscript.

\section*{Competing interests}
The authors declare no competing interests.

\section*{Funding}

This study was supported by the Conselho Nacional de Desenvolvimento Científico e Tecnológico (CNPq; processes 314603/2023-9, 441444/2023-7, and 444724/2024-9). This research is also part of INCT TILD-IAR, funded by CNPq (process 408490/2024-1).

\end{document}